\documentclass[11pt]{article}

\usepackage[margin=2.2cm]{geometry}
\usepackage[T1]{fontenc}
\usepackage{newtxtext,newtxmath}
\usepackage{microtype}
\usepackage{amsmath}
\usepackage{graphicx}
\usepackage{booktabs}
\usepackage{xcolor}
\usepackage[numbers,sort&compress]{natbib}
\usepackage{caption}
\usepackage{authblk}
\usepackage[colorlinks=true,linkcolor=blue!50!black,citecolor=blue!50!black,urlcolor=blue!50!black]{hyperref}
\usepackage{listings}
\usepackage{hyperref}
\usepackage[capitalise,noabbrev]{cleveref}

\crefname{lstlisting}{Listing}{Listings}

\title{Pushing tensor networks to the limit:\\1 million qubits quantum annealing simulation}
\newcommand{\MI}{TIF Lab, Dipartimento di Fisica, Universit\`a degli Studi di Milano, Milan, Italy.}
\newcommand{\INFN}{INFN, Sezione di Milano, I-20133 Milan, Italy.}
\author[1]{Ilia A. Luchnikov}
\author[1,2,3]{Stefano Carrazza}
\author[1]{Leandro Aolita}
\affil[1]{Quantum Research Center, Technology Innovation Institute, Abu Dhabi, UAE}
\affil[2]{\MI}
\affil[3]{\INFN}
\date{}

\begin{document}
\maketitle

\begin{abstract}
  Belief propagation (BP) has turned graph tensor networks into a practical tool for simulating the dynamics of large quantum systems with nontrivial geometry. In existing implementations, however, BP and the gauging and truncation routines built on top of it are executed tensor by tensor, which leaves modern accelerators idle and limits practical system sizes to a few thousand qubits. We show that these routines can be \emph{compiled} into a short, size-independent sequence of batched operations: tensors of equal degree are stacked into one tall tensor, all messages into one tall message, and every BP sweep, gauge transformation, gate layer and truncation becomes a handful of batched contractions and decompositions executed on a GPU in parallel. A layer of commuting diagonal two-qubit gates, such as the $ZZ$ gates of Trotterized annealing, is applied by a new simple update algorithm for messages, which, unlike the conventional sequential simple update algorithm for the Vidal gauge, runs on the GPU in parallel over all bonds. This allows us to approximately simulate Trotterized adiabatic quantum annealing, within the BP approximation at fixed bond dimension, on random $3$-regular graphs with up to one million qubits and $1.5\times10^{10}$ two-qubit gates on a single GPU, two to four orders of magnitude more qubits than in typical TN simulations of quantum dynamics.
\end{abstract}

\section{Introduction}
\label{sec:intro}

Quantum annealing (QA)~\cite{kadowaki1998,farhi2000,hauke2020,albash2018} is one of the most mature routes to applying quantum hardware to combinatorial optimization~\cite{abbas2023,yarkoni2022,tasseff2024}, and annealing processors with thousands of qubits are now used to probe coherent many-body dynamics at scale~\cite{king2023,king2025}. Whether such devices can outperform classical computation depends on the best available classical simulation, and over the last years this question has triggered a fast-moving race between quantum experiments and tensor-network (TN) simulations.

On the TN side, the key development has been the use of belief propagation~\cite{mezard2009,yedidia2005,kirkley2021} to approximately contract and gauge TNs on arbitrary graphs~\cite{alkabetz2021,tindall2023gauging,sahu2022,guo2023blockbp}. BP-gauged graph TNs were shown to reproduce the 127-qubit kicked Ising experiment~\cite{kim2023utility} on a heavy-hex superconducting processor on a laptop~\cite{tindall2024ibm}, and were later extended to two- and three-dimensional disordered annealing dynamics of the type studied on annealing hardware~\cite{tindall2025dwave,king2025}. Complementary approaches use hyper-optimized exact and approximate contraction~\cite{gray2021hyper,gray2024approx}, give fast and converged simulations of the same kicked Ising experiment~\cite{begusic2024}, and systematically improve BP by loop series expansions~\cite{evenbly2024loop,chertkov2006loop}. PEPS- and PEPO-based simulations~\cite{patra2024,liao2023,anand2023} complete the picture, and on the exact contraction side large batched GPU and supercomputer contractions have closed the gap with random circuit sampling experiments~\cite{pan2022bigbatch,liu2021sunway}. Common to the approximate approaches is that accuracy is pushed by increasing the bond dimension or by systematic corrections, while the system size stays in the range of $10^2$ to a few $10^3$ qubits, set by the experiments being benchmarked.

In a previous work~\cite{luchnikov2024gtqa} we used BP-based simulation of QA as an \emph{optimization solver}: the annealing dynamics of an $N$-qubit Ising problem is simulated with a graph TN of maximal bond dimension $\chi$, a classical solution is read out from the final state, and its quality is compared with that of state-of-the-art classical optimization heuristics. On random $3$-regular graphs with $N=1000$ qubits, $\chi=4$ was already sufficient to obtain solutions competitive with these heuristics. That implementation, like most BP-based codes~\cite{fishman2022itensor,gray2018quimb}, processed tensors and messages one by one; its longest run, with $\chi=32$ and $1.2$ million two-qubit gates, took close to ten days on a single CPU core, and its largest circuit, simulated with $\chi=4$, had $4.8$ million two-qubit gates. Since the work per tensor at small $\chi$ is tiny, such codes are dominated by interpreter and kernel launch overhead and cannot exploit accelerators.

In this work we remove this bottleneck. Our main observation is that every subroutine of a BP-based TN simulator acts on each vertex through the \emph{same} small contraction, which depends only on the vertex degree. We therefore compile the problem graph once: tensors of equal degree are stacked into one tall tensor, with one row per vertex, all messages are stacked into one tall message, and the graph connectivity is recorded once into tables of message indices that route messages between the rows. Every algorithmic step then becomes a fixed number of batched GPU kernels, and the system size enters only as the number of rows. Our second contribution is a simple update algorithm for messages. The conventional update~\cite{jiang2008simpleupdate} applies two-qubit gates one after another, since gates that share a qubit cannot be applied independently. For a layer of commuting gates we instead compute the BP messages of the state after the whole layer directly from the messages before it, so all bonds are updated at once, and the update is parallelizable the same way as BP. Together, compilation and the simple update for messages let a single GPU approximately simulate QA of one million qubits.

We benchmark the simulator on random quadratic unconstrained binary optimization (QUBO) and MaxCut instances against the 39 heuristics of the MQLib library~\cite{dunning2018mqlib}; one of them is the library's baseline, a random assignment improved by single-flip local search, and the others are published heuristics for MaxCut and QUBO. On random $3$-regular QUBO instances, we simulate annealing with bond dimension $\chi=4$ for $N$ from $10^3$ to $10^6$ qubits, up to $1.5\times10^{10}$ two-qubit gates. At $N=10^3$ the simulated annealer is close to the best heuristics; from $N=10^4$ on it returns lower energies than all of them, and the energy per spin it reaches does not drift with $N$. On $3$-regular MaxCut, due to its strong degeneracy, the final state is a superposition of many optimal solutions, and a solution is extracted by simulating quantum measurements. Sampling the measurement outcomes adds overhead and requires a larger bond dimension, $\chi=16$, so here we simulate smaller sizes, $N=10^3$ and $N=10^4$.

\section{Methods}
\label{sec:methods}

\subsection{Graph tensor networks and belief propagation}
\label{sec:bp}

\begin{figure}[t]
  \centering
  \includegraphics[width=\textwidth]{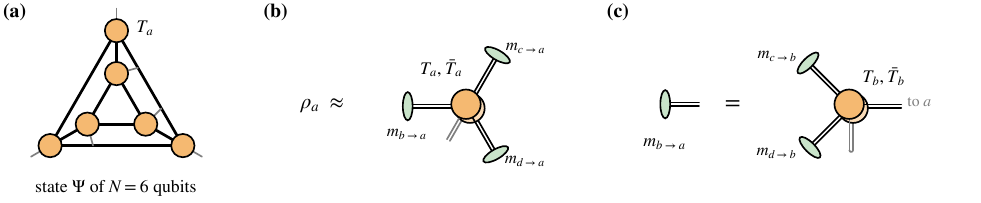}
  \caption{\textbf{Belief propagation on a graph tensor network.} (a) A state $\Psi$ of $6$ qubits on a $3$-regular graph: one tensor (orange disc) per qubit, with a physical index (short grey line) and bonds of dimension at most $\chi$. (b) A pair of stacked discs is a tensor (front) and its complex conjugate (behind); each line of a pair of bonds or physical indices ends on its own disc, green ellipses are messages. A grey loop joining the two physical indices means that they are contracted with each other. Contracting $T_a$, $\bar T_a$ and the messages arriving at $a$, with the physical indices left open, gives the BP approximation of $\rho_a$, \cref{eq:rho}. (c) BP update: $m_{b\to a}$ is the contraction of $T_b$ and $\bar T_b$, with their physical indices contracted, their bond indices towards its other neighbours $c$ and $d$ contracted with the messages arriving from them, and the bond indices towards $a$ open, \cref{eq:bp}.}
  \label{fig:bp}
\end{figure}

We briefly recall the method of Ref.~\cite{luchnikov2024gtqa}, which builds on Refs.~\cite{alkabetz2021,tindall2023gauging,tindall2024ibm}; derivations can be found there. Let $G$ be the problem graph with vertex set $V$ and edge set $E$, and $N=|V|$. A state of $N$ qubits is represented as a graph TN with one tensor $T_a$ per vertex (\cref{fig:bp}(a)): $T_a$ has one physical index $s\in\{0,1\}$, the qubit, and one bond index $i_{ab}$ of dimension at most $\chi$ per edge $\{a,b\}$ incident to $a$, shared with $T_b$; $\partial a$ denotes the neighbours of $a$. We write $T_a[s,i]$, where $i$ stands for all bond indices of $T_a$. Contracting all bond indices gives the amplitudes of the state $\Psi$.

Local quantities, such as the reduced density matrix $\rho_a$ of qubit $a$, require the \emph{environment} $E_a$ of $T_a$: the norm network $\langle\Psi|\Psi\rangle$ with $T_a$ and its complex conjugate $\bar T_a$ removed, a tensor with two indices $i_{ab}$, $j_{ab}$ per edge of $a$, one from the side of $\Psi$ and one from the side of its complex conjugate $\bar\Psi$. Its exact contraction is intractable in general. BP replaces the environment by a product of \emph{messages}, one positive semidefinite $\chi\times\chi$ matrix $m_{b\to a}$ per directed edge $b\to a$,
\begin{equation}
  E_a[i,j]\approx\prod_{b\in\partial a}m_{b\to a}[i_{ab},j_{ab}],
  \label{eq:env}
\end{equation}
so that the density matrix follows from $T_a$, $\bar T_a$ and the incoming messages of $a$ (\cref{fig:bp}(b)),
\begin{equation}
  \rho_a[s,s']\propto\sum_{i,j}T_a[s,i]\,\bar T_a[s',j]\prod_{b\in\partial a}m_{b\to a}[i_{ab},j_{ab}],
  \label{eq:rho}
\end{equation}
where $\propto$ means equality up to normalization. The messages are fixed by the self-consistency condition (\cref{fig:bp}(c))
\begin{equation}
  m_{b\to a}[i_{ab},j_{ab}]\propto\sum_{s}\sum_{i,j\,:\,i_{ab},j_{ab}\ \text{fixed}}T_b[s,i]\,\bar T_b[s,j]\prod_{c\in\partial b,\,c\neq a}m_{c\to b}[i_{bc},j_{bc}],
  \label{eq:bp}
\end{equation}
In words, $T_b$ and $\bar T_b$ are contracted over the physical index; on every other edge $\{b,c\}$, $c\neq a$, the bond indices $i_{bc}$ and $j_{bc}$ are contracted with the incoming message $m_{c\to b}$; the pair $i_{ab},j_{ab}$ on the edge towards $a$ is left open and becomes the two indices of $m_{b\to a}$. For the derivation of \cref{eq:env,eq:rho,eq:bp} and of the subroutines below we refer to Refs.~\cite{luchnikov2024gtqa,alkabetz2021,tindall2023gauging}. On trees BP is exact: the messages follow from a single sweep from the leaves inwards and back. On loopy graphs the BP equation is iterated to a fixed point, and the result is accurate on graphs without short loops, such as random $3$-regular graphs~\cite{luchnikov2024gtqa,tindall2023gauging}. Still, on loopy graphs, BP is not guaranteed to converge. We therefore damp the iteration: each message is replaced by an exponential moving average, $\alpha$ times its old value plus $1-\alpha$ times its updated value, with damping $0\le\alpha<1$; $\alpha=0$ is plain BP.

\begin{figure}[t]
  \centering
  \includegraphics[width=\textwidth]{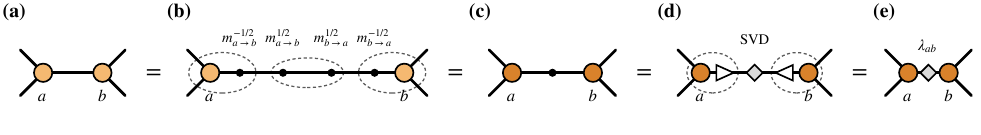}
  \caption{\textbf{From converged messages to the Vidal gauge}, shown for one edge $\{a,b\}$; the same is done on every edge at once. Only the layer of $\Psi$ is drawn; the layer of $\bar\Psi$ carries the complex conjugate matrices. (a) Tensors $T_a$, $T_b$ (light discs) with converged messages. (b) The identities $m_{a\to b}^{-1/2}m_{a\to b}^{1/2}$ and $m_{b\to a}^{1/2}m_{b\to a}^{-1/2}$ are inserted on the bond, and the tensors grouped by the dashed lines are contracted: $T_a$ with $m_{a\to b}^{-1/2}$, $T_b$ with $m_{b\to a}^{-1/2}$, and the two square roots in the middle into one bond matrix. (c) After the grouping (dark discs and the bond matrix), all messages are identities, since $m_{a\to b}^{-1/2}\,m_{a\to b}\,m_{a\to b}^{-1/2}=1$. (d) A singular value decomposition of the bond matrix gives two isometries (triangles) and the nonnegative diagonal $\lambda_{ab}$ (diamond); the isometries are absorbed into the neighbouring tensors, which leaves the messages identities, since an isometry and its conjugate cancel in an identity message. (e) All messages are identities and the bond carries the Schmidt values $\lambda_{ab}$, approximate ones on loopy graphs: this is the Vidal gauge.}
  \label{fig:gauge}
\end{figure}

Converged messages also fix the gauge. For every edge $\{a,b\}$, the two messages $m_{a\to b}$ and $m_{b\to a}$ give, through a matrix square root of each and one singular value decomposition, a pair of gauge matrices and a vector $\lambda_{ab}$ of approximate Schmidt values of the bond. Inserting the gauge matrices on every bond brings the network into the Vidal gauge~\cite{vidal2003,tindall2023gauging}, in which bond $\{a,b\}$ carries $\lambda_{ab}$; the procedure is shown in \cref{fig:gauge}. In the BP view, the Vidal gauge is defined as follows: all messages are identities, and every edge $\{a,b\}$ carries a diagonal matrix $\lambda_{ab}$ with nonnegative entries. It is then straightforward to show that these entries are the Schmidt values of the bond on trees, and approximations of them on arbitrary graphs. Keeping the $\chi$ largest entries of $\lambda_{ab}$ truncates the bond. For a single bond of a tree this truncation is optimal; on loopy graphs $\lambda_{ab}$ are only approximate Schmidt values, and when many bonds are truncated at once, as below, the result depends in principle on the order of the truncations~\cite{luchnikov2024gtqa,tindall2023gauging}. In the regime of small truncation errors in which we work, we observe that this does not noticeably affect the results. We store the state in the symmetric gauge, where $\lambda_{ab}^{1/2}$ is absorbed into each of the two tensors of the bond. In this gauge the BP fixed point is, up to normalization, $m_{a\to b}=\mathrm{diag}(\lambda_{ab})$ whenever the Vidal gauge is exact, so BP warm-started from these messages converges in a few iterations.

\subsection{Trotterized annealing}
\label{sec:trotter}

Let $X_a$ and $Z_a$ be the Pauli operators of qubit $a$. We consider problem Hamiltonians of Ising form on $G$, with real couplings $J_{ab}$ and fields $h_a$, and the annealing Hamiltonian
\begin{equation}
  H_P=\sum_{\{a,b\}\in E}J_{ab}Z_aZ_b+\sum_{a\in V}h_aZ_a,
  \qquad
  H(s)=s\sum_{a}X_a+(1-s)H_P,
  \label{eq:ham}
\end{equation}
where the subscript $P$ stands for the problem being solved: $H_P$ is diagonal in the computational basis and encodes a classical optimization problem, whose optimal solutions are its ground states. We drive $s$ from $1$ to $0$ starting from the ground state $|-\rangle^{\otimes N}$ of $\sum_a X_a$. With total time $T$, we use $K$ first-order Trotter layers of step $\tau=T/K$ and a linear schedule $s_k=1-k/K$, $k=1,\dots,K$, so the first layer is applied at $s_1=1-1/K$ and the last at $s_K=0$. Layer $k$ applies
\begin{equation}
  U_k = \prod_a e^{-i s_k\tau X_a}\;\prod_a e^{-i(1-s_k)\tau\,h_aZ_a}\;\prod_{\{a,b\}\in E} g_{ab},
  \qquad g_{ab}=e^{-i\theta_{ab}Z_aZ_b},\quad \theta_{ab}=(1-s_k)\tau J_{ab}.
  \label{eq:layer}
\end{equation}
Single-qubit gates act on the physical index of one tensor and change neither the gauge nor the messages: in a message, the physical index of a tensor is contracted with that of its conjugate, where a unitary and its conjugate cancel. The two-qubit gates $g_{ab}$ of a layer, the $ZZ$ layer, are applied with the simple update algorithm for messages described next. Since the single-qubit gates leave the messages unchanged, the BP refinement after them is needed only because the truncation of the $ZZ$ layer moves the messages away from the BP fixed point of the truncated network; it can therefore equally be done before or after the single-qubit gates. After the single-qubit gates we return to the symmetric gauge and refine the messages by warm-started BP iterations, once per layer, until their relative change drops below a threshold $\epsilon_{\rm BP}$ or an iteration cap $n_{\rm BP}$ is reached (\cref{tab:params}).

\subsection{Simple update algorithm for messages}
\label{sec:su}

The simple update~\cite{jiang2008simpleupdate} keeps a network in the Vidal gauge while two-qubit gates are applied: after each gate it updates the Schmidt values and the two tensors of the bond locally. It is, however, fundamentally sequential. For two gates that share a qubit, the update of the second gate depends on the result of the first, so the gates of a layer cannot in general be applied in parallel; Ref.~\cite{luchnikov2024gtqa} applied them one by one. We propose an equivalent scheme that avoids this. Instead of updating the Vidal gauge, we update the messages, in such a way that after the whole $ZZ$ layer they satisfy the BP equation~\eqref{eq:bp} of the new network after a single update. Given messages that satisfy the BP equation, the Vidal gauge follows by a local computation on every bond (\cref{sec:bp}). Because $ZZ$ gates commute with each other, the new messages depend only on the messages before the layer, so the update is not sequential and is parallelized trivially.

\begin{figure}[t]
  \centering
  \includegraphics[width=\textwidth]{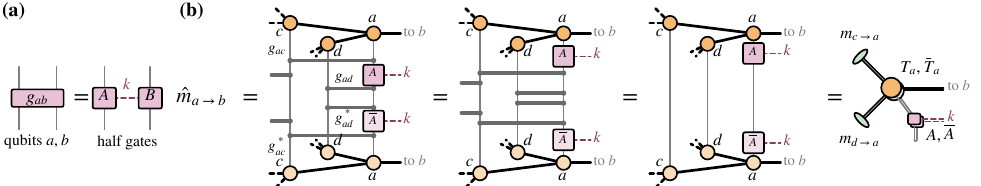}
  \caption{\textbf{Simple update algorithm for messages.} (a) Every $ZZ$ gate $g_{ab}$ of the layer is split, e.g.\ by a singular value decomposition, into two diagonal half gates $A$ and $B$, one per qubit, joined by an extra index $k$ (dashed) of dimension $2$. The index $k$ joins the bond $\{a,b\}$, so the whole layer is absorbed exactly and every bond dimension doubles. (b) The new message $\hat m_{a\to b}$ of the directed edge $a\to b$ after the $ZZ$ layer, whose bond indices include $k$, in four equal forms, read from left to right. First form: the network seen from the side, tensors of $\Psi$ on top, conjugates at the bottom, physical indices vertical; $c,d$ are the other neighbours of $a$, dotted bonds lead to the rest of the network, bars are $ZZ$ gates, and only some gates are drawn. Second form: all gates are diagonal and commute, so they are moved along the physical indices until every gate stands next to its own conjugate, the pairs nested around the middle; $A$ and $\overline{A}$ stay outside. Third form: every pair cancels, $g^\dagger g=1$, from the inside out; only $A$ and $\overline{A}$ remain, moved next to $T_a$ and $\bar T_a$, and what remains is the network before the layer with the half gate inserted. Fourth form: the environment of $T_a$ in the network before the layer is given by the old messages $m_{c\to a}$, $c\in\partial a$, $c\neq b$, so $\hat m_{a\to b}$ is a single BP update of \cref{fig:bp}(c) with $A,\overline{A}$ on the physical index and $k$ joining the bond to $b$. No iteration is needed, and since the new messages depend only on the old ones, all bonds are updated at once, not gate after gate. The two new messages of every bond give its gauge matrices and approximate Schmidt values as in \cref{sec:bp}, and keeping the $\chi$ largest of them truncates the bond back to $\chi$.}
  \label{fig:su}
\end{figure}

The update is explained step by step in \cref{fig:su}.

To our knowledge, this update of a whole layer of overlapping commuting gates from the messages before the layer has not been used before; existing BP-based simulators apply the gates of a layer one by one, or in groups of gates that do not share a qubit, and refresh the messages in between~\cite{tindall2024ibm,tindall2023gauging}. Since the new message $\hat m_{a\to b}$ is a BP update, the simple update for messages is parallelized exactly like BP (\cref{sec:tall}).

\subsection{Simulation steps}
\label{sec:steps}

A simulation of QA consists of the following steps.
\begin{enumerate}
  \item Prepare the initial state $|-\rangle^{\otimes N}$ as a graph TN with bond dimension $1$. All bonds share one bond dimension, which grows by at most a factor of $2$ per $ZZ$ layer (\cref{fig:su}(a)) until it reaches $\chi$;
  \item For every Trotter layer $k=1,\dots,K$ of \cref{eq:layer}:
  \begin{enumerate}
    \item apply the $ZZ$ layer by the simple update for messages, bring the network to the Vidal gauge and truncate every bond to $\chi$ (\cref{sec:su});
    \item apply the single-qubit gates $e^{-i(1-s_k)\tau h_aZ_a}$ and $e^{-is_k\tau X_a}$;
    \item return to the symmetric gauge and refine the messages by warm-started BP (\cref{sec:bp}).
  \end{enumerate}
  \item Read out a solution from the final state (\cref{sec:readout}).
\end{enumerate}
In step 2(a), computing both the Schmidt values and the gauge matrices involves a singular value decomposition. Singular values below a cutoff $\epsilon_{\rm pinv}$ (see \cref{tab:params} for $\epsilon_{\rm pinv}$ values used in numerical experiments) are set to zero. Steps 2 and 3 are executed over the tall tensors (\cref{sec:tall}).

\subsection{Compilation into tall tensors}
\label{sec:compile}

The steps above repeat the same small contraction on every vertex and every edge. At small $\chi$ this contraction is tiny: for $\chi=4$ the tensor of a degree-3 vertex has only $128$ entries. Executed tensor by tensor, on a CPU or with one GPU kernel per tensor, the cost is dominated by overhead rather than arithmetic. We remove this overhead by a compilation step, performed once per problem graph, after which every algorithmic step is a few large batched operations. Three algorithms carry the whole simulator: compilation of the problem into tall tensors, BP over tall tensors and the simple update for messages over tall tensors. We explain them below with diagrams; their code is given in Appendix~\ref{app:code}. The rest of the subroutines can be derived from them trivially.

\begin{figure}[t]
  \centering
  \includegraphics[width=\textwidth]{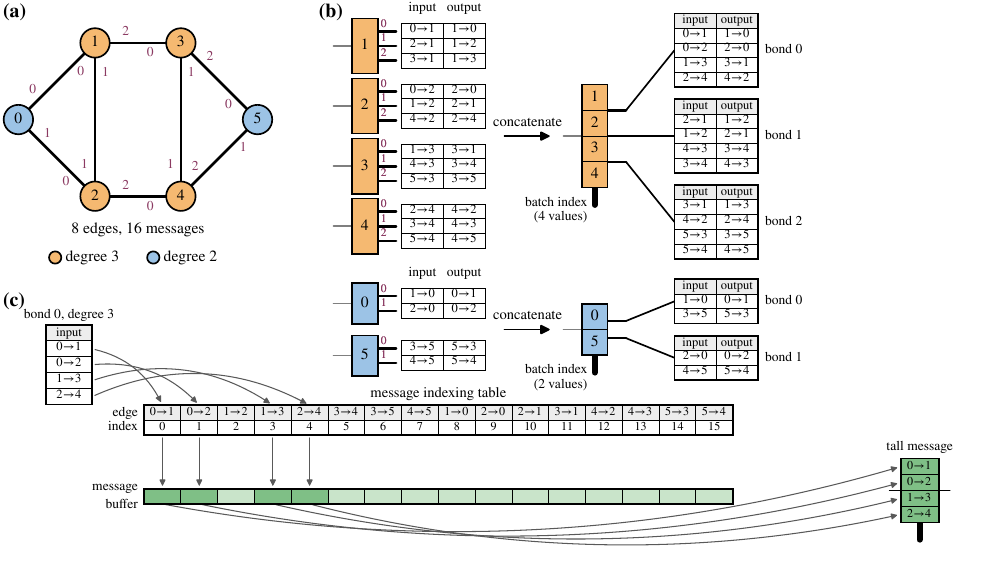}
  \caption{\textbf{Compilation into tall tensors.} (a) Example graph with vertices of degree $2$ and $3$, $8$ edges and $16$ directed messages; the small numbers next to every vertex number its bond indices. The compilation is performed once per problem graph; after it the graph itself is no longer used. (b) For every tensor (box, physical index in grey, bond indices numbered as in (a)) we list, per bond index, the input message, which arrives through this bond index, and the output message, which leaves through it. Tensors of equal degree are concatenated into one tall tensor per degree, one row per vertex; the new batch index (thick leg) runs over the vertices of the given degree. The lists are concatenated in the same way into an input and an output message table per bond index of the tall tensor, with rows aligned with the rows of the tall tensor. These tables encode the neighbours of every vertex and so represent the graph implicitly. In the $3$-regular instances of \cref{sec:results} there is one tall tensor with $N$ rows. (c) All messages are stored in one tall message, the message buffer, whose rows are numbered by the message indexing table. The tall message entering bond index $0$ of the degree-$3$ tall tensor is built by looking up the input column of its table in the message indexing table and gathering the corresponding rows of the buffer. Its rows then enter the rows of the tall tensor one to one, with the two bond indices of the tall message being contracted one with the corresponding bond index of the tall tensor and the other one with that of the complex-conjugated tall tensor (\cref{fig:batched}). Outgoing messages are scattered back into the buffer in the same way through the output tables. In the code of Appendix~\ref{app:code} both lookups are done at compilation, and the tables store buffer indices directly.}
  \label{fig:stacking}
\end{figure}

The compilation is shown in \cref{fig:stacking}.

\subsection{BP and simple update for messages over tall tensors}
\label{sec:tall}

\begin{figure}[t]
  \centering
  \includegraphics[width=\textwidth]{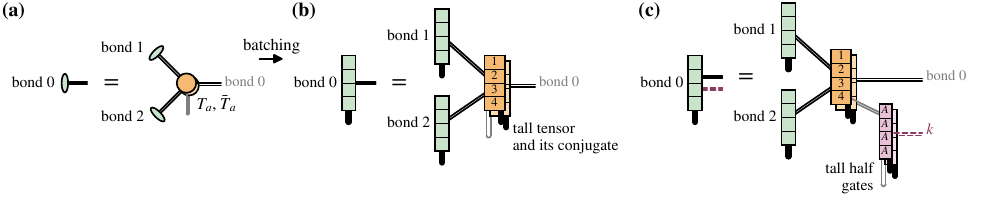}
  \caption{\textbf{BP update and simple update for messages over tall tensors.} (a) The BP update of \cref{fig:bp}(c) for vertex $a$ and outgoing bond index $0$: $T_a$, $\bar T_a$ and the messages arriving through bond indices $1$ and $2$ are contracted. (b) The same diagram with every object replaced by its tall counterpart from \cref{fig:stacking}. The batch indices (thick legs) are not summed over: for every value of the batch index, an independent contraction (over bond indices $1$ and $2$) is performed, so all of them are done in parallel on a GPU as one batch contraction. This gives the outgoing bond-$0$ messages of all degree-$3$ vertices, which are then scattered into the new tall message. One BP iteration is, for every degree and bond index, a few gathers, one batch contraction and one scatter; damping, normalization and the convergence test act on the whole tall message. The number of operations, i.e.\ of batch contractions, gathers and scatters, does not depend on $N$: $N$ is the dimension of the batch index, so instead of $N$ small contractions there is one batch contraction, and the parallelization over $N$ is delegated to the GPU. (c) The simple update for messages of \cref{fig:su}(b): the same contraction, run once per $ZZ$ layer, with the tall half gates inserted on the physical index. The half gates are stored one row per directed edge, like the messages, and gathered like the outgoing messages, so a whole $ZZ$ layer costs one sweep of batch contractions. Batched matrix square roots of all rows of the new tall message and one batched singular value decomposition over all bonds give the gauge matrices and approximate Schmidt values, and truncation keeps the $\chi$ largest of them in every row.}
  \label{fig:batched}
\end{figure}

\Cref{fig:batched} shows how one BP iteration and the simple update for messages are executed over tall tensors.

Single-qubit gates, the return to the symmetric gauge, density matrices and the batched projections of \cref{sec:readout} likewise act row by row on the tall tensors and gather messages through the same message tables.

All contractions are dispatched through CuPy~\cite{okuta2017cupy} as batched \texttt{einsum} calls to cuTENSOR~\cite{bayraktar2023cuquantum}.

\subsection{Read-out}
\label{sec:readout}

For non-degenerate QUBO instances the final state of the QA algorithm is close to a product state~\cite{luchnikov2024gtqa}, and we read the solution from the single-qubit density matrices, $x_a=\mathrm{sign}\langle Z_a\rangle$. For degenerate MaxCut instances the final state is a superposition of many optimal cuts, and we simulate a projective measurement of all qubits by BP-guided sequential sampling~\cite{luchnikov2024gtqa,mezard2009}. Ref.~\cite{luchnikov2024gtqa} reconverged BP after every measured qubit. Here we measure the most polarized unmeasured qubit, reconverge BP, project in one batched step all qubits whose probability of one outcome exceeds a threshold $p_{\rm th}=0.99$, and reconverge BP again. This replaces $N$ BP runs by two per greedy step, and the number of greedy steps is set by the qubits that remain undetermined after the batched projections.

\section{Results}
\label{sec:results}

\subsection{Problem instances and settings}

Random $3$-regular graphs are generated with NetworkX~\cite{hagberg2008networkx,steger1999}. For QUBO instances $J_{ab}$ and $h_a$ are drawn independently from the uniform distribution on $[-1,1]$; the random fields make the minimum non-degenerate. For MaxCut, $J_{ab}=1$ and $h_a=0$, so that minimizing $H_P$ maximizes the cut, $\mathrm{cut}=(|E|-E_P)/2$, where $|E|$ is the number of edges and $E_P(x)=\sum J_{ab}x_ax_b+\sum h_ax_a$ is the Ising energy of a solution $x\in\{\pm1\}^N$. We always report $E_P$ of the returned solution, lower being better. All parameters, taken from the raw data, are listed in \cref{tab:params}. The Trotter step follows from the annealing schedule, $\tau=T/K$. Convergence in $\chi$ and $\tau$ and the comparison with exact dynamics on small instances were studied in Ref.~\cite{luchnikov2024gtqa}; here we use the bond dimensions found sufficient there and report the energies of the returned solutions.

We compare against the 39 heuristics of MQLib~\cite{dunning2018mqlib}, including its baseline. MQLib gives every heuristic a runtime limit, $100\,$s unless noted in \cref{tab:params}, but a heuristic can exceed it. We therefore also stop every heuristic at a hard time limit and report it as missing if it has not returned a solution by then. For QUBO with $N=10^4$ and $10^5$ no hard limit was set, and every heuristic returned a solution. For QUBO with $N=10^6$ the hard limit was set to $200\,$s because unlimited execution did not terminate in a reasonable time. For each instance, the relative gap of a solver is $\delta=(E_P-E_{\rm best})/|E_{\rm best}|$, where $E_{\rm best}$ is the lowest energy found on that instance by any solver, the simulated annealer included; every solver that found $E_{\rm best}$, ties included, has $\delta=0$. The comparison concerns solution quality at a fixed classical budget and is not a time-to-solution benchmark.

The number of BP iterations per layer depends on the instance and on the schedule. For QUBO, BP reached $\epsilon_{\rm BP}$ before the iteration cap in every layer for $N\ge10^5$; at $N=10^4$ it did so in every layer for six instances and hit the cap in at most $20\%$ of the layers for the others. For MaxCut with $N=10^3$, damped BP hit the cap in $1\%$ to $69\%$ of the layers. When the cap is hit, BP stops and the messages of its last update, without damping, are used. They are not at a BP fixed point, so the approximate Schmidt values and gauge matrices of the next $ZZ$ layer are computed from inexact environments, which adds to the error of that layer.

\begin{table}[t]
\centering
\small
\caption{\textbf{Parameters of all numerical experiments,} all on random $3$-regular graphs. $N$: qubits; $n_{\rm inst}$: number of instances; $\chi$: maximal bond dimension; $T$: total annealing time; $K$: Trotter layers; $\tau=T/K$: time step; $n_{\rm BP}$: BP iteration cap per layer; $\alpha$: message damping; $N_{2q}=K|E|$: two-qubit gates. Read-out ``Bloch'' uses $\mathrm{sign}\langle Z_a\rangle$, ``meas.'' uses BP-guided sampling with $p_{\rm th}=0.99$. BP convergence threshold $\epsilon_{\rm BP}$ and singular value cutoff $\epsilon_{\rm pinv}$ (\cref{sec:steps}): $\epsilon_{\rm BP}=\epsilon_{\rm pinv}=10^{-6}$ for QUBO and $10^{-5}$ for MaxCut. $t_{\rm wall}$: simulation wall time, for $n_{\rm inst}=10$ the range over instances; $M_{\rm peak}$: peak allocated memory (\cref{sec:resources}).}
\label{tab:params}
\setlength{\tabcolsep}{4pt}
\begin{tabular}{lrrrrrrrlrrrr}
\toprule
problem & $N$ & $n_{\rm inst}$ & $\chi$ & $T$ & $K$ & $\tau$ & $n_{\rm BP}$ / $\alpha$ & read-out & MQLib limit & $N_{2q}$ & $t_{\rm wall}$ [h] & $M_{\rm peak}$ [GB]\\
\midrule
QUBO & $10^3$ & 1 & 4 & 200 & $10^3$ & 0.2 & 75 / 0 & Bloch & 10\,s & $1.5\times10^6$ & - & 0.027\\
QUBO & $10^4$ & 10 & 4 & 2000 & $10^4$ & 0.2 & 75 / 0 & Bloch & 100\,s & $1.5\times10^8$ & 0.65--0.88 & 0.27\\
QUBO & $10^5$ & 1 & 4 & 2000 & $10^4$ & 0.2 & 75 / 0 & Bloch & 100\,s & $1.5\times10^9$ & 7.0 & 2.7\\
QUBO & $10^6$ & 1 & 4 & 2000 & $10^4$ & 0.2 & 75 / 0 & Bloch & 100\,s & $1.5\times10^{10}$ & 172 & 27\\
\midrule
MaxCut & $10^3$ & 10 & 16 & 200 & $10^3$ & 0.2 & 250 / 0.5 & meas. & 100\,s & $1.5\times10^6$ & 0.71--2.19 & 1.4\\
MaxCut & $10^4$ & 1 & 16 & 200 & $10^3$ & 0.2 & 250 / 0.5 & meas. & 100\,s & $1.5\times10^7$ & 18.5 & 14\\
\bottomrule
\end{tabular}
\end{table}

\subsection{Computational resources}
\label{sec:resources}

All runs, except the QUBO run with $N=10^3$ on a CPU, use a single NVIDIA RTX A6000 GPU with $48\,$GB of memory. Tensors and messages are stored in double precision. The peak memory is reached in the simple update for messages, when all its intermediate tensors of \cref{fig:batched}(c) are allocated at the same time. The most expensive QUBO run, $N=10^6$ with $\chi=4$ and $K=10^4$, has a peak memory of $27\,$GB and took $172\,$h. The most expensive MaxCut run, $N=10^4$ with $\chi=16$ and $K=10^3$, has a peak memory of $14\,$GB and took $18.5\,$h, of which $11.9\,$h is the batched measurement. The wall time and the peak memory of every run are listed in \cref{tab:params}. From $N=10^5$ to $N=10^6$ the wall time grows by a factor of $25$, while the number of qubits grows by $10$; the excess is due to the number of BP iterations per layer, which is about $2.5$ times larger at $N=10^6$.

\subsection{QUBO on random 3-regular graphs up to one million qubits}

\begin{figure}[t]
  \centering
  \includegraphics[width=\textwidth]{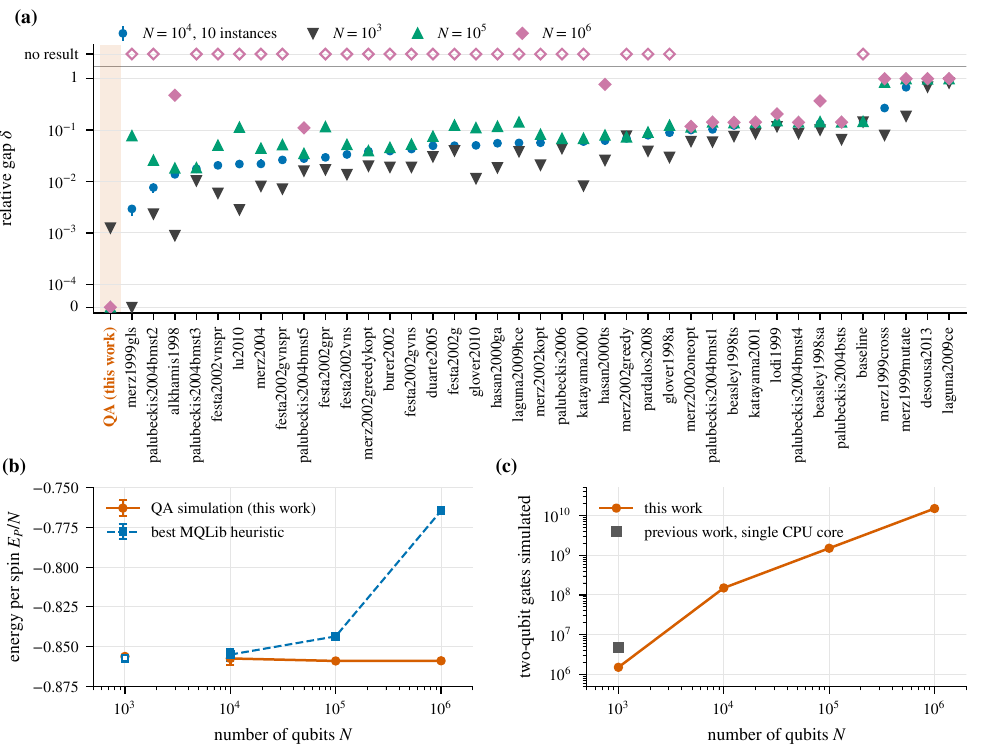}
  \caption{\textbf{QUBO on random 3-regular graphs.} (a) Relative gap $\delta$ of every solver on a symmetric-log axis, linear for $\delta<10^{-4}$ and logarithmic above, so that exact ties with the best solution, $\delta=0$, lie on the bottom line. Solvers are ordered by the median over the 10 instances with $N=10^4$ (circles); here the bars span the minimum to the maximum over instances. Other markers show the single instances with $N=10^3$, $10^5$ and $10^6$; open markers in the top row, labelled ``no result'', mark heuristics that returned no solution for that $N$. The full comparison is listed in \cref{tab:full}. (b) Energy per spin reached by the simulated annealer and by the best heuristic versus $N$; here the error bars at $N=10^4$ are standard deviations over instances; at $N=10^3$ (open markers) the simulated annealer used a ten times shorter schedule, $T=200$, and the heuristics a $10\,$s budget, so this point is not part of the comparison across $N$. (c) Number of simulated two-qubit gates versus $N$, compared with Ref.~\cite{luchnikov2024gtqa}. Parameters as in \cref{tab:params}.}
  \label{fig:qubo}
\end{figure}

\Cref{fig:qubo} summarizes the QUBO results. All runs use $\chi=4$, the value found sufficient for near-adiabatic evolution in Ref.~\cite{luchnikov2024gtqa}. For $N\ge10^4$ the schedule is the same for every $N$, and at $N=10^6$ the simulated circuit is more than three orders of magnitude larger than in Ref.~\cite{luchnikov2024gtqa} (\cref{fig:qubo}(c)).

At $N=10^3$, where even the $10\,$s budget is ample for the heuristics, the simulated annealer is close to the best of them: only two heuristics find a lower energy, and the typical heuristic is clearly worse. From $N=10^4$ on the simulated annealer finds the lowest energy of all solvers on every instance (\cref{fig:qubo}(a)). Its lead grows with $N$: at $N=10^5$ the best heuristic falls further behind, and at $N=10^6$ most heuristics return no solution within the time limit, while those that do are far behind.

The growing lead partly reflects the fixed heuristic budget, which becomes insufficient as $N$ grows. A budget-independent indicator is the energy per spin $E_P/N$ (\cref{fig:qubo}(b)). Random $3$-regular QUBO is self-averaging, so a simulation whose accuracy does not degrade with size should reach an $N$-independent energy per spin. This is what we observe: from $N=10^4$ to $N=10^6$, where the schedule is the same, the energy per spin of the simulated annealer stays within the instance-to-instance spread, whereas that of the best heuristic degrades. The point at $N=10^3$, obtained with a ten times shorter schedule ($T=200$) and a $10\,$s heuristic budget, is shown for reference only. Since BP-based truncation and gauging errors are local, one expects the error per spin not to grow with $N$ at fixed $\chi$ and schedule, and the data are consistent with this expectation.

\subsection{MaxCut on random 3-regular graphs}

\begin{figure}[t]
  \centering
  \includegraphics[width=\textwidth]{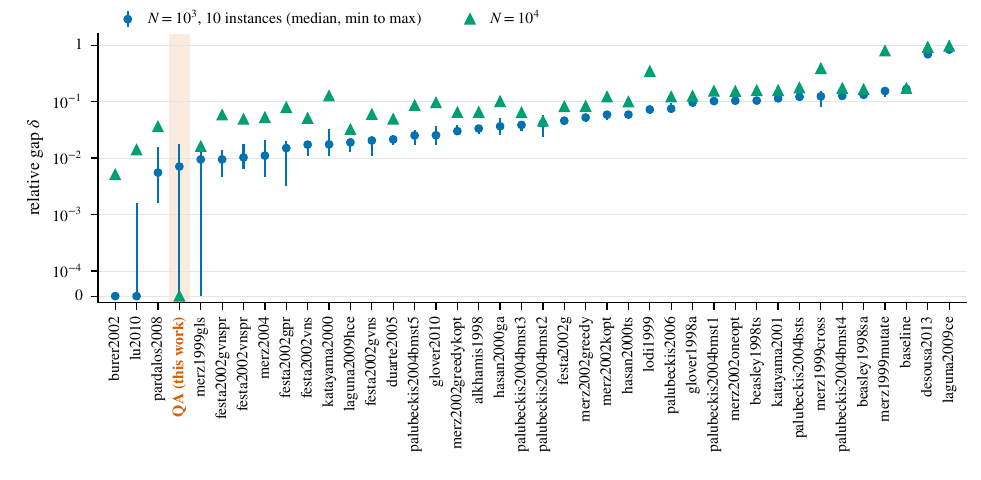}
  \caption{\textbf{MaxCut on random 3-regular graphs.} Relative gap $\delta$ of all solvers on the symmetric-log axis of \cref{fig:qubo}(a), ordered by the median over 10 instances with $N=10^3$ (circles, bars span minimum to maximum over instances); triangles show the single instance with $N=10^4$, on which the simulated annealer (shaded column) finds the largest cut. Exact ties with the best solution, $\delta=0$, lie on the bottom line. All heuristics returned a solution. The full comparison is listed in \cref{tab:full}. Parameters as in \cref{tab:params}.}
  \label{fig:maxcut}
\end{figure}

MaxCut is degenerate, the final annealed state is strongly entangled~\cite{luchnikov2024gtqa}, and a solution is obtained by a simulated measurement. We therefore use a larger bond dimension, damped BP with more iterations, a shorter schedule and the batched measurement of \cref{sec:readout} (\cref{tab:params}). The results are shown in \cref{fig:maxcut}. At $N=10^3$ the simulated annealer is among the best solvers but usually not the best: a few heuristics, most consistently \textsc{burer2002} and \textsc{lu2010}, find larger cuts, while the typical heuristic is clearly worse. At $N=10^4$ the simulated annealer finds the largest cut of all solvers.

\Cref{tab:summary} summarizes all experiments.

\begin{table}[t]
\centering
\small
\caption{\textbf{Summary of solution quality} on random $3$-regular graphs. Rank: position of the simulated annealer among all solvers that returned a solution, $1$ is best, and solvers with equal energy share the better rank; ``of $n$'' counts the solvers that returned a solution, and for $n_{\rm inst}=10$ the range over instances is given. $\Delta_{\rm best}=(E_{\rm QA}-E_{\rm h})/|E_{\rm h}|$, where $E_{\rm QA}$ is the energy of the simulated annealer and $E_{\rm h}$ that of the best heuristic on the same instance; $\Delta_{\rm med}$ is the same with the median heuristic. Both are medians over instances; negative values mean that the simulated annealer is better. Parameters in \cref{tab:params}.}
\label{tab:summary}
\begin{tabular}{lrrlrr}
\toprule
problem & $N$ & $n_{\rm inst}$ & rank & $\Delta_{\rm best}$ & $\Delta_{\rm med}$\\
\midrule
QUBO & $10^3$ & 1 & 3 of 40 & $1.3\times10^{-3}$ & $-2.9\times10^{-2}$\\
QUBO & $10^4$ & 10 & 1 of 40 & $-2.9\times10^{-3}$ & $-6.0\times10^{-2}$\\
QUBO & $10^5$ & 1 & 1 of 40 & $-1.8\times10^{-2}$ & $-1.2\times10^{-1}$\\
QUBO & $10^6$ & 1 & 1 of 16 & $-1.2\times10^{-1}$ & $-2.6\times10^{-1}$\\
MaxCut & $10^3$ & 10 & 1--10 of 40 & $7.1\times10^{-3}$ & $-3.8\times10^{-2}$\\
MaxCut & $10^4$ & 1 & 1 of 40 & $-5.1\times10^{-3}$ & $-1.1\times10^{-1}$\\
\bottomrule
\end{tabular}
\end{table}

\section{Discussion}
\label{sec:discussion}

BP-based graph TN simulation of quantum dynamics compiles into a fixed, size-independent sequence of batched GPU kernels acting on tall tensors and tall messages, and this suffices to simulate QA of one million qubits with $1.5\times10^{10}$ two-qubit gates on a single GPU. The compilation does not change the approximation of Ref.~\cite{luchnikov2024gtqa}, only how the computation is laid out; sparse, locally tree-like optimization problems with a million variables are thus within reach of classical simulation of the quantum algorithm itself.

The remaining limitation is the BP approximation itself, which neglects correlations carried by loops of the graph. Two directions address it and inherit the batched layout. Loop series and cluster expansions~\cite{chertkov2006loop,evenbly2024loop,kirkley2021} and generalized BP~\cite{yedidia2005,guo2023blockbp} correct the BP environment by contributions of short loops; after compilation, loops of a given length fall into a few shape classes, each of which can be stacked into tall tensors and processed as one batch, exactly as vertices of equal degree. To address dynamics with high entanglement, influence matrix BP~\cite{park2025ifbp,lerose2021im,sonner2021im} passes messages in time rather than in space: each message is a matrix product state over time steps describing the effect of one branch of the graph on the whole trajectory of a qubit. It does not truncate spatial entanglement, which limits our method on degenerate problems such as MaxCut, and its update rule is identical for vertices of equal degree, so the compilation of \cref{sec:compile} applies directly. On the side of convergence, tree-reweighted BP~\cite{wainwright2003trw} admits message passing schemes that provably converge~\cite{kolmogorov2006trws} and would remove the need for damping; a generalization to quantum tensor networks is not yet known. Finally, the layout is agnostic to the circuit and extends to QAOA and quench dynamics on hardware connectivity graphs, and to several GPUs by splitting the rows of tall tensors among them.

\section*{Code and data availability}

The full code for this paper is available at \url{https://github.com/LuchnikovI/bqa}. Release v0.2.2, archived on Zenodo~\cite{bqa_zenodo}, contains the scripts of all numerical experiments of \cref{tab:params}, with their instance seeds, and the per-instance result files behind \cref{tab:summary,tab:full} and \cref{fig:qubo,fig:maxcut}. The comparison with MQLib additionally requires the wrapper package \texttt{mqlib\_wrap}~\cite{mqlib_wrap}, version 0.1.0.

\section*{Acknowledgments}
We thank Stefano Mensa and Esperanza Cuenca Gomez for helpful discussions.
The numerical experiments were performed on the HPC infrastructure of the Quantum Research Center of the Technology Innovation Institute. The text of this paper was written with extensive use of Claude Code. All AI-generated material was carefully reviewed and revised by the authors, who take full responsibility for the content. AI tools were used to generate part of the test suite; the simulator itself was written without AI.

\bibliographystyle{unsrtnat}
\bibliography{refs}

@article{luchnikov2024gtqa,
  author  = {Luchnikov, Ilia A. and Tiunov, Egor S. and Haug, Tobias and Aolita, Leandro},
  title   = {Large-scale quantum annealing simulation with tensor networks and belief propagation},
  journal = {arXiv preprint arXiv:2409.12240},
  year    = {2024}
}

@article{kadowaki1998,
  author  = {Kadowaki, Tadashi and Nishimori, Hidetoshi},
  title   = {Quantum annealing in the transverse {I}sing model},
  journal = {Phys. Rev. E},
  volume  = {58},
  pages   = {5355},
  year    = {1998}
}

@article{farhi2000,
  author  = {Farhi, Edward and Goldstone, Jeffrey and Gutmann, Sam and Sipser, Michael},
  title   = {Quantum computation by adiabatic evolution},
  journal = {arXiv preprint quant-ph/0001106},
  year    = {2000}
}

@article{hauke2020,
  author  = {Hauke, Philipp and Katzgraber, Helmut G. and Lechner, Wolfgang and Nishimori, Hidetoshi and Oliver, William D.},
  title   = {Perspectives of quantum annealing: Methods and implementations},
  journal = {Rep. Prog. Phys.},
  volume  = {83},
  pages   = {054401},
  year    = {2020}
}

@article{albash2018,
  author  = {Albash, Tameem and Lidar, Daniel A.},
  title   = {Adiabatic quantum computation},
  journal = {Rev. Mod. Phys.},
  volume  = {90},
  pages   = {015002},
  year    = {2018}
}

@article{abbas2023,
  author  = {Abbas, Amira and others},
  title   = {Challenges and opportunities in quantum optimization},
  journal = {Nat. Rev. Phys.},
  volume  = {6},
  pages   = {718--735},
  year    = {2024},
  doi     = {10.1038/s42254-024-00770-9}
}

@article{king2023,
  author  = {King, Andrew D. and others},
  title   = {Quantum critical dynamics in a 5,000-qubit programmable spin glass},
  journal = {Nature},
  volume  = {617},
  pages   = {61},
  year    = {2023}
}

@article{king2025,
  author  = {King, Andrew D. and others},
  title   = {Beyond-classical computation in quantum simulation},
  journal = {Science},
  volume  = {388},
  pages   = {199--204},
  year    = {2025},
  doi     = {10.1126/science.ado6285}
}

@article{tindall2025dwave,
  author  = {Tindall, Joseph and Mello, Antonio and Fishman, Matthew and Stoudenmire, E. Miles and Sels, Dries},
  title   = {Dynamics of disordered quantum systems with two- and three-dimensional tensor networks},
  journal = {Science},
  volume  = {392},
  pages   = {868--872},
  year    = {2026},
  doi     = {10.1126/science.adx2728}
}

@article{tindall2024ibm,
  author  = {Tindall, Joseph and Fishman, Matthew and Stoudenmire, E. Miles and Sels, Dries},
  title   = {Efficient tensor network simulation of {IBM}'s {E}agle kicked {I}sing experiment},
  journal = {PRX Quantum},
  volume  = {5},
  pages   = {010308},
  year    = {2024}
}

@article{tindall2023gauging,
  author  = {Tindall, Joseph and Fishman, Matthew},
  title   = {Gauging tensor networks with belief propagation},
  journal = {SciPost Phys.},
  volume  = {15},
  pages   = {222},
  year    = {2023}
}

@article{kim2023utility,
  author  = {Kim, Youngseok and others},
  title   = {Evidence for the utility of quantum computing before fault tolerance},
  journal = {Nature},
  volume  = {618},
  pages   = {500},
  year    = {2023}
}

@article{begusic2024,
  author  = {Begu\v{s}i\'{c}, Tomislav and Gray, Johnnie and Chan, Garnet Kin-Lic},
  title   = {Fast and converged classical simulations of evidence for the utility of quantum computing before fault tolerance},
  journal = {Sci. Adv.},
  volume  = {10},
  pages   = {eadk4321},
  year    = {2024}
}

@article{gray2021hyper,
  author  = {Gray, Johnnie and Kourtis, Stefanos},
  title   = {Hyper-optimized tensor network contraction},
  journal = {Quantum},
  volume  = {5},
  pages   = {410},
  year    = {2021}
}

@article{gray2024approx,
  author  = {Gray, Johnnie and Chan, Garnet Kin-Lic},
  title   = {Hyperoptimized approximate contraction of tensor networks with arbitrary geometry},
  journal = {Phys. Rev. X},
  volume  = {14},
  pages   = {011009},
  year    = {2024}
}

@article{evenbly2024loop,
  author  = {Evenbly, Glen and Pancotti, Nicola and Milsted, Ashley and Gray, Johnnie and Chan, Garnet Kin-Lic},
  title   = {Loop series expansions for tensor networks},
  journal = {Phys. Rev. Research},
  volume  = {8},
  pages   = {013245},
  year    = {2026},
  doi     = {10.1103/vqks-cr6x}
}

@article{chertkov2006loop,
  author  = {Chertkov, Michael and Chernyak, Vladimir Y.},
  title   = {Loop series for discrete statistical models on graphs},
  journal = {J. Stat. Mech.},
  pages   = {P06009},
  year    = {2006}
}

@article{kirkley2021,
  author  = {Kirkley, Alec and Cantwell, George T. and Newman, M. E. J.},
  title   = {Belief propagation for networks with loops},
  journal = {Sci. Adv.},
  volume  = {7},
  pages   = {eabf1211},
  year    = {2021}
}

@article{alkabetz2021,
  author  = {Alkabetz, Roy and Arad, Itai},
  title   = {Tensor networks contraction and the belief propagation algorithm},
  journal = {Phys. Rev. Research},
  volume  = {3},
  pages   = {023073},
  year    = {2021}
}

@article{sahu2022,
  author  = {Sahu, Subhayan and Swingle, Brian},
  title   = {Efficient tensor network simulation of quantum many-body physics on sparse graphs},
  journal = {arXiv preprint arXiv:2206.04701},
  year    = {2022}
}

@article{guo2023blockbp,
  author  = {Guo, Chu and Poletti, Dario and Arad, Itai},
  title   = {Block belief propagation algorithm for two-dimensional tensor networks},
  journal = {Phys. Rev. B},
  volume  = {108},
  pages   = {125111},
  year    = {2023}
}

@article{patra2024,
  author  = {Patra, Siddhartha and Jahromi, Saeed S. and Singh, Sukhbinder and Or\'{u}s, Rom\'{a}n},
  title   = {Efficient tensor network simulation of {IBM}'s largest quantum processors},
  journal = {Phys. Rev. Research},
  volume  = {6},
  pages   = {013326},
  year    = {2024}
}

@article{liao2023,
  author  = {Liao, Hai-Jun and Wang, Kang and Zhou, Zong-Sheng and Zhang, Pan and Xiang, Tao},
  title   = {Simulation of {IBM}'s kicked {I}sing experiment with projected entangled pair operator},
  journal = {arXiv preprint arXiv:2308.03082},
  year    = {2023}
}

@article{anand2023,
  author  = {Anand, Sajant and Temme, Kristan and Kandala, Abhinav and Zaletel, Michael},
  title   = {Classical benchmarking of zero noise extrapolation beyond the exactly-verifiable regime},
  journal = {arXiv preprint arXiv:2306.17839},
  year    = {2023}
}

@article{pan2022bigbatch,
  author  = {Pan, Feng and Zhang, Pan},
  title   = {Simulation of quantum circuits using the big-batch tensor network method},
  journal = {Phys. Rev. Lett.},
  volume  = {128},
  pages   = {030501},
  year    = {2022}
}

@inproceedings{liu2021sunway,
  author    = {Liu, Yong (Alexander) and others},
  title     = {Closing the ``quantum supremacy'' gap: achieving real-time simulation of a random quantum circuit using a new {S}unway supercomputer},
  booktitle = {Proceedings of the International Conference for High Performance Computing, Networking, Storage and Analysis (SC21)},
  year      = {2021}
}

@article{jiang2008simpleupdate,
  author  = {Jiang, H. C. and Weng, Z. Y. and Xiang, T.},
  title   = {Accurate determination of tensor network state of quantum lattice models in two dimensions},
  journal = {Phys. Rev. Lett.},
  volume  = {101},
  pages   = {090603},
  year    = {2008}
}

@article{vidal2003,
  author  = {Vidal, Guifr\'{e}},
  title   = {Efficient classical simulation of slightly entangled quantum computations},
  journal = {Phys. Rev. Lett.},
  volume  = {91},
  pages   = {147902},
  year    = {2003}
}

@book{mezard2009,
  author    = {M\'{e}zard, Marc and Montanari, Andrea},
  title     = {Information, Physics, and Computation},
  publisher = {Oxford University Press},
  year      = {2009}
}

@article{yedidia2005,
  author  = {Yedidia, Jonathan S. and Freeman, William T. and Weiss, Yair},
  title   = {Constructing free-energy approximations and generalized belief propagation algorithms},
  journal = {IEEE Trans. Inf. Theory},
  volume  = {51},
  pages   = {2282},
  year    = {2005}
}

@inproceedings{wainwright2003trw,
  author    = {Wainwright, Martin J. and Jaakkola, Tommi S. and Willsky, Alan S.},
  title     = {Tree-reweighted belief propagation algorithms and approximate {ML} estimation by pseudo-moment matching},
  booktitle = {International Workshop on Artificial Intelligence and Statistics},
  pages     = {308--315},
  year      = {2003}
}

@article{dunning2018mqlib,
  author  = {Dunning, Iain and Gupta, Swati and Silberholz, John},
  title   = {What works best when? {A} systematic evaluation of heuristics for {M}ax-{C}ut and {QUBO}},
  journal = {INFORMS J. Comput.},
  volume  = {30},
  pages   = {608},
  year    = {2018}
}

@article{steger1999,
  author  = {Steger, Angelika and Wormald, Nicholas C.},
  title   = {Generating random regular graphs quickly},
  journal = {Combin. Probab. Comput.},
  volume  = {8},
  pages   = {377},
  year    = {1999}
}

@techreport{hagberg2008networkx,
  author      = {Hagberg, Aric A. and Schult, Daniel A. and Swart, Pieter J.},
  title       = {Exploring network structure, dynamics, and function using {N}etwork{X}},
  institution = {Los Alamos National Laboratory},
  year        = {2008}
}

@inproceedings{okuta2017cupy,
  author    = {Okuta, Ryosuke and Unno, Yuya and Nishino, Daisuke and Hido, Shohei and Loomis, Crissman},
  title     = {{CuPy}: A {N}um{P}y-compatible library for {NVIDIA} {GPU} calculations},
  booktitle = {Proceedings of Workshop on Machine Learning Systems (LearningSys) at NeurIPS},
  year      = {2017}
}

@inproceedings{bayraktar2023cuquantum,
  author    = {Bayraktar, Harun and others},
  title     = {{cuQuantum SDK}: A high-performance library for accelerating quantum science},
  booktitle = {2023 IEEE International Conference on Quantum Computing and Engineering (QCE)},
  pages     = {1050--1061},
  year      = {2023},
  doi       = {10.1109/QCE57702.2023.00119}
}

@article{fishman2022itensor,
  author  = {Fishman, Matthew and White, Steven R. and Stoudenmire, E. Miles},
  title   = {The {ITensor} software library for tensor network calculations},
  journal = {SciPost Phys. Codebases},
  pages   = {4},
  year    = {2022}
}

@article{gray2018quimb,
  author  = {Gray, Johnnie},
  title   = {quimb: A python package for quantum information and many-body calculations},
  journal = {J. Open Source Softw.},
  volume  = {3},
  pages   = {819},
  year    = {2018}
}

@article{lerose2021im,
  author  = {Lerose, Alessio and Sonner, Michael and Abanin, Dmitry A.},
  title   = {Influence matrix approach to many-body {F}loquet dynamics},
  journal = {Phys. Rev. X},
  volume  = {11},
  pages   = {021040},
  year    = {2021}
}

@article{sonner2021im,
  author  = {Sonner, Michael and Lerose, Alessio and Abanin, Dmitry A.},
  title   = {Influence functional of many-body systems: Temporal entanglement and matrix-product state representation},
  journal = {Ann. Phys.},
  volume  = {435},
  pages   = {168677},
  year    = {2021}
}

@article{park2025ifbp,
  author  = {Park, Gunhee and Gray, Johnnie and Chan, Garnet Kin-Lic},
  title   = {Simulating quantum dynamics in two-dimensional lattices with tensor network influence functional belief propagation},
  journal = {Phys. Rev. B},
  volume  = {112},
  pages   = {174310},
  year    = {2025},
  doi     = {10.1103/7jzt-xhn6}
}

@article{kolmogorov2006trws,
  author  = {Kolmogorov, Vladimir},
  title   = {Convergent tree-reweighted message passing for energy minimization},
  journal = {IEEE Trans. Pattern Anal. Mach. Intell.},
  volume  = {28},
  pages   = {1568},
  year    = {2006}
}

@article{yarkoni2022,
  author  = {Yarkoni, Sheir and Raponi, Elena and B{\"a}ck, Thomas and Schmitt, Sebastian},
  title   = {Quantum annealing for industry applications: introduction and review},
  journal = {Reports on Progress in Physics},
  volume  = {85},
  number  = {10},
  pages   = {104001},
  year    = {2022},
  doi     = {10.1088/1361-6633/ac8c54}
}

@article{tasseff2024,
  author  = {Tasseff, Byron and Albash, Tameem and Morrell, Zachary and Vuffray, Marc and Lokhov, Andrey Y. and Misra, Sidhant and Coffrin, Carleton},
  title   = {On the emerging potential of quantum annealing hardware for combinatorial optimization},
  journal = {Journal of Heuristics},
  volume  = {30},
  pages   = {325--358},
  year    = {2024},
  doi     = {10.1007/s10732-024-09530-5}
}

@misc{bqa_zenodo,
  author    = {Luchnikov, Ilia},
  title     = {{BQA}: large-scale quantum annealing emulator based on tensor networks and belief propagation},
  year      = {2026},
  publisher = {Zenodo},
  note      = {Version 0.2.2},
  doi       = {10.5281/zenodo.25303812},
  url       = {https://doi.org/10.5281/zenodo.25303812}
}

@misc{mqlib_wrap,
  author       = {Luchnikov, Ilia},
  title        = {mqlib\_wrap: a {Python} wrapper of {MQLib}},
  year         = {2026},
  howpublished = {\url{https://github.com/LuchnikovI/mqlib_wrap}},
  note         = {Version 0.1.0, commit dd6114b}
}

\appendix
\section{Code of some of the algorithms}
\label{app:code}

The three algorithms of \cref{sec:compile,sec:tall} are given below as Python code (version 3.12 or later).

\subsection{Tensor interface}

The code is written against two abstract types (\cref{lst:interface}). \texttt{Tensor} is a dense complex array whose first index is the batch index, and \texttt{IndicesTensor} is an integer vector of batch indices. We give only their interface and leave it unimplemented. The assignments \texttt{assign\_slice} and \texttt{assign\_index} set one batch index at a time; they are not batched and are used only during compilation. Every other method is a batched array operation: a gather or a scatter along the batch index by an \texttt{IndicesTensor}, an elementwise conjugation, a normalization or a distance, or a batch contraction, in which the batch index is never summed over. Once implemented with a GPU array library, e.g.\ CuPy~\cite{okuta2017cupy} with cuTENSOR~\cite{bayraktar2023cuquantum}, each of them is one or a few GPU kernels, which is efficient due to the parallelism over the batch index.

The batch contractions are as follows. \texttt{contract\_with\_msgs(j, msgs)} contracts bond index \texttt{j} of a tall tensor with the first index of aligned tall messages, whose second index takes its place. \texttt{contract\_except\_bond(i, other)} contracts a tall tensor with \texttt{other}, its conjugate, over all indices except the batch index and bond index \texttt{i}, and returns tall messages of shape $(\texttt{batch\_size},\chi,\chi)$. \texttt{contract\_except\_bond\_with\_half\_gates(i, other, half\_gates)} does the same with aligned tall half gates and their conjugates acting on the physical index, and joins their index $k$ to bond index \texttt{i}, which returns tall messages of shape $(\texttt{batch\_size},2\chi,2\chi)$. \texttt{trace\_normalize\_msgs} normalizes every row to unit trace, and \texttt{get\_l2\_dist} is the distance between two tall messages that is used as the convergence test.

\begin{lstlisting}[caption={Interface of tall tensors and of integer index vectors.},label=lst:interface]
from typing import Self


class IndicesTensor:

    def __init__(self, batch_size: int) -> None:
        raise NotImplementedError()

    def assign_index(self, batch_index: int, value: int) -> None:
        raise NotImplementedError()


class Tensor:

    def __init__(self, shape: tuple[int, ...]) -> None:
        raise NotImplementedError()

    @property
    def shape(self) -> tuple[int, ...]:
        raise NotImplementedError()

    def assign_slice(self, batch_index: int, tensor: Self):
        raise NotImplementedError()

    def gather(self, indices: IndicesTensor) -> Self:
        raise NotImplementedError()

    def get_l2_dist(self, other: Self) -> float:
        raise NotImplementedError()

    def make_with_same_shape(self) -> Self:
        raise NotImplementedError()

    def conj(self) -> Self:
        raise NotImplementedError()

    def scatter(self, indices: IndicesTensor, tensor: Self) -> None:
        raise NotImplementedError()

    def contract_with_msgs(self, bond_position: int, msgs: Self) -> Self:
        raise NotImplementedError()

    def contract_except_bond(self, bond_position: int, other: Self) -> Self:
        raise NotImplementedError()

    def trace_normalize_msgs(self) -> Self:
        raise NotImplementedError()

    def contract_except_bond_with_half_gates(
            self,
            bond_position: int,
            other: Self,
            half_gates: Self,
    ) -> Self:
        raise NotImplementedError()
\end{lstlisting}

\subsection{Compilation into tall tensors}

\Cref{lst:compile} compiles the problem graph, given as a list of neighbour lists, and the tensors of the vertices, whose bond indices are ordered as the neighbour lists. \texttt{group\_by\_degree} splits the vertices by degree, and \texttt{make\_edge\_to\_index} numbers the directed edges, i.e.\ the rows of the tall message. \texttt{make\_tall\_tensor} stacks the tensors of one degree into a tall tensor of shape $(\texttt{batch\_size},\chi,\dots,\chi,2)$. For one degree and one bond index, \texttt{make\_tall\_index} records, row by row, the row of the tall message arriving through this bond index (\texttt{is\_input=True}) or leaving through it (\texttt{is\_input=False}). \texttt{compile\_to\_tall\_representation} returns the tall tensors and the two index vectors of every degree and bond index. Compilation runs once per problem graph on the CPU, and its cost is linear in the number of edges.

\begin{lstlisting}[caption={Compilation of the problem into tall tensors.},label=lst:compile]
type Node = int
type Neighbors = list[Node]
type Graph = list[Neighbors]
type SubGraph = list[tuple[Node, Neighbors]]
type Edge = tuple[Node, Node]
type Index = int
type Degree = int

def group_by_degree(graph: Graph) -> dict[Degree, SubGraph]:
    grouped_graph = {}
    for node, neighbors in enumerate(graph):
        degree = len(neighbors)
        if degree in grouped_graph:
            grouped_graph[degree].append((node, neighbors))
        else:
            grouped_graph[degree] = [(node, neighbors)]
    return grouped_graph


def make_edge_to_index(graph: Graph) -> dict[Edge, Index]:
    index = 0
    edge_to_index = {}
    for node, neighbors in enumerate(graph):
        for neighbor in neighbors:
            edge_to_index[(node, neighbor)] = index
            index += 1
    return edge_to_index


def make_tall_tensor(
        grouped_graph: dict[Degree, SubGraph],
        degree: Degree,
        tensors: list[Tensor],
) -> Tensor:
    batch_size = len(grouped_graph[degree])
    chi = tensors[0].shape[0]
    tall_tensor_shape = (batch_size,) + degree * (chi,) + (2,)
    tall_tensor = Tensor(tall_tensor_shape)
    for batch_index, (node, _) in enumerate(grouped_graph[degree]):
        tall_tensor.assign_slice(batch_index, tensors[node])
    return tall_tensor


def make_tall_index(
        grouped_graph: dict[Degree, SubGraph],
        edge_to_index: dict[Edge, Index],
        degree: Degree,
        bond_position: int,
        *,
        is_input: bool,
) -> IndicesTensor:
    tall_index = IndicesTensor(len(grouped_graph[degree]))
    for batch_index, (node, neighbors) in enumerate(grouped_graph[degree]):
        neighbor = neighbors[bond_position]
        if is_input:
            index_value = edge_to_index[(neighbor, node)]
        else:
            index_value = edge_to_index[(node, neighbor)]
        tall_index.assign_index(batch_index, index_value)
    return tall_index


def compile_to_tall_representation(graph: Graph, tensors: list[Tensor]) -> dict:
    grouped_graph = group_by_degree(graph)
    edge_to_index = make_edge_to_index(graph)
    degree_to_tall_tensor = {
        degree: make_tall_tensor(grouped_graph, degree, tensors)
        for degree
        in grouped_graph
    }
    degree_to_msgs_indices = {
        degree: [
            {
                "input_msgs": make_tall_index(
                    grouped_graph,
                    edge_to_index,
                    degree,
                    bond_position,
                    is_input=True,
                ),
                "output_msgs": make_tall_index(
                    grouped_graph,
                    edge_to_index,
                    degree,
                    bond_position,
                    is_input=False,
                ),
            }
            for bond_position
            in range(degree)
        ]
        for degree
        in grouped_graph
    }
    return {
        "degree_to_tall_tensor": degree_to_tall_tensor,
        "degree_to_msgs_indices": degree_to_msgs_indices
    }
\end{lstlisting}

\subsection{BP over tall tensors}

\Cref{lst:bp} is the BP iteration of \cref{fig:batched}. For every degree and every outgoing bond index \texttt{i}, the tall tensor is contracted with the incoming tall messages gathered for all bond indices \texttt{j} other than \texttt{i}, then with its conjugate over all indices but bond \texttt{i}, and the result is scattered into the rows of the outgoing messages. The new tall message is normalized, and the iteration stops when it no longer changes within \texttt{eps} or after \texttt{max\_iters} iterations. Damping, used for MaxCut, replaces \texttt{msgs = new\_msgs} by the weighted sum of the old and the new tall message. The initial tall message is always built from the current approximate Schmidt values, $m_{a\to b}=\mathrm{diag}(\lambda_{ab})$, as in the symmetric gauge of \cref{sec:bp}.

\begin{lstlisting}[caption={BP over tall tensors.},label=lst:bp]
def run_tall_bp(
        tall_representation: dict,
        msgs: Tensor,
        eps: float,
        max_iters: int,
) -> Tensor:
    degree_to_tall_tensor = tall_representation["degree_to_tall_tensor"]
    degree_to_msgs_indices = tall_representation["degree_to_msgs_indices"]
    for _ in range(max_iters):
        new_msgs = msgs.make_with_same_shape()
        for degree, tall_tensor in degree_to_tall_tensor.items():
            msgs_indices = degree_to_msgs_indices[degree]
            tall_tensor_down = tall_tensor.conj()
            for i in range(degree):
                tall_tensor_up = tall_tensor
                for j in range(degree):
                    if j != i:
                        input_msgs = msgs.gather(msgs_indices[j]["input_msgs"])
                        tall_tensor_up = tall_tensor_up.contract_with_msgs(j, input_msgs)
                output_msgs = tall_tensor_up.contract_except_bond(i, tall_tensor_down)
                new_msgs.scatter(msgs_indices[i]["output_msgs"], output_msgs)
        new_msgs = new_msgs.trace_normalize_msgs()
        if new_msgs.get_l2_dist(msgs) < eps:
            return new_msgs
        msgs = new_msgs
    return msgs
\end{lstlisting}

\subsection{Simple update for messages over tall tensors}

\Cref{lst:su} is the simple update for messages of \cref{fig:su}. \texttt{make\_tall\_half\_gates} stacks the half gates into a tall array of shape $(\texttt{batch\_size},2,2,2)$, indexed like the tall message, with indices $k$, output and input physical index; \texttt{half\_gates[(a, b)]} is the half of the gate on the edge $\{a,b\}$ that acts on qubit $a$. \texttt{run\_tall\_simple\_update\_msgs} is one sweep of \cref{lst:bp} without iteration, in which the half gates of the outgoing rows are gathered and inserted on the physical index; the new tall message has bond dimension $2\chi$. It takes the BP fixed point before the $ZZ$ layer as input, and the incoming messages need no gate because all other gates of the layer cancel against their conjugates. Gauge matrices, Schmidt values and truncation then follow by batched matrix square roots and singular value decompositions, as in \cref{sec:tall}.

\begin{lstlisting}[caption={Simple update for messages over tall tensors.},label=lst:su]
def make_tall_half_gates(graph: Graph, half_gates: dict[Edge, Tensor]) -> Tensor:
    edge_to_index = make_edge_to_index(graph)
    tall_half_gates = Tensor((len(edge_to_index), 2, 2, 2))
    for edge, index in edge_to_index.items():
        tall_half_gates.assign_slice(index, half_gates[edge])
    return tall_half_gates


def run_tall_simple_update_msgs(
        tall_representation: dict,
        msgs: Tensor,
        tall_half_gates: Tensor,
) -> Tensor:
    degree_to_tall_tensor = tall_representation["degree_to_tall_tensor"]
    degree_to_msgs_indices = tall_representation["degree_to_msgs_indices"]
    batch_size, chi, _ = msgs.shape
    new_msgs = Tensor((batch_size, 2 * chi, 2 * chi))
    for degree, tall_tensor in degree_to_tall_tensor.items():
        msgs_indices = degree_to_msgs_indices[degree]
        tall_tensor_down = tall_tensor.conj()
        for i in range(degree):
            tall_tensor_up = tall_tensor
            for j in range(degree):
                if j != i:
                    input_msgs = msgs.gather(msgs_indices[j]["input_msgs"])
                    tall_tensor_up = tall_tensor_up.contract_with_msgs(j, input_msgs)
            half_gates = tall_half_gates.gather(msgs_indices[i]["output_msgs"])
            output_msgs = tall_tensor_up.contract_except_bond_with_half_gates(
                i, tall_tensor_down, half_gates
            )
            new_msgs.scatter(msgs_indices[i]["output_msgs"], output_msgs)
    return new_msgs.trace_normalize_msgs()
\end{lstlisting}

\section{Full comparison with the MQLib heuristics}
\label{app:full}

\Cref{tab:full} lists the relative gap $\delta$ of every solver in every experiment of \cref{tab:params}, which \cref{fig:qubo}(a) and \cref{fig:maxcut} show graphically.

\begin{table}[h]
\centering
\small
\caption{\textbf{Relative gap of every solver,} in units of $10^{-3}$, i.e.\ $10^3\delta$; for $n_{\rm inst}=10$ the median over instances. $0$ marks an exact tie with the best solution found on the instance, a dash a heuristic that returned no solution. Rows are ordered as in \cref{fig:qubo}(a). Parameters in \cref{tab:params}.}
\label{tab:full}
\begin{tabular}{lrrrrrr}
\toprule
 & \multicolumn{4}{c}{QUBO} & \multicolumn{2}{c}{MaxCut}\\
\cmidrule(lr){2-5}\cmidrule(lr){6-7}
solver & $10^3$ & $10^4$ & $10^5$ & $10^6$ & $10^3$ & $10^4$\\
\midrule
\textbf{QA (this work)} & 1.3 & 0 & 0 & 0 & 7.1 & 0\\
\textsc{merz1999gls} & 0 & 2.9 & 76.9 & -- & 9.5 & 16.0\\
\textsc{palubeckis2004bmst2} & 2.4 & 7.6 & 25.6 & -- & 41.1 & 44.9\\
\textsc{alkhamis1998} & 0.9 & 13.8 & 18.0 & 475.6 & 33.3 & 64.4\\
\textsc{palubeckis2004bmst3} & 10.4 & 17.7 & 18.3 & -- & 38.6 & 63.4\\
\textsc{festa2002vnspr} & 5.9 & 20.6 & 50.3 & -- & 10.3 & 48.7\\
\textsc{lu2010} & 2.8 & 21.8 & 112.4 & -- & 0 & 13.9\\
\textsc{merz2004} & 8.1 & 21.9 & 43.7 & -- & 11.0 & 52.1\\
\textsc{festa2002gvnspr} & 7.2 & 26.2 & 51.3 & -- & 9.5 & 57.8\\
\textsc{palubeckis2004bmst5} & 16.1 & 27.8 & 34.5 & 110.0 & 25.2 & 85.1\\
\textsc{festa2002gpr} & 17.1 & 29.4 & 115.0 & -- & 15.0 & 78.3\\
\textsc{festa2002vns} & 13.8 & 33.5 & 51.7 & -- & 17.3 & 50.5\\
\textsc{merz2002greedykopt} & 20.1 & 38.7 & 39.3 & -- & 30.0 & 63.9\\
\textsc{burer2002} & 19.1 & 39.0 & 45.2 & -- & 0 & 5.1\\
\textsc{festa2002gvns} & 19.1 & 42.7 & 52.6 & -- & 20.5 & 59.5\\
\textsc{duarte2005} & 30.5 & 49.4 & 74.9 & -- & 21.4 & 48.9\\
\textsc{festa2002g} & 39.7 & 49.6 & 123.1 & -- & 45.8 & 81.2\\
\textsc{glover2010} & 11.5 & 50.3 & 109.8 & -- & 25.4 & 95.3\\
\textsc{hasan2000ga} & 18.6 & 55.4 & 116.3 & -- & 36.5 & 100.0\\
\textsc{laguna2009hce} & 38.3 & 56.2 & 141.2 & -- & 19.0 & 32.0\\
\textsc{merz2002kopt} & 21.0 & 56.6 & 81.7 & -- & 58.6 & 120.6\\
\textsc{palubeckis2006} & 44.1 & 58.8 & 67.9 & -- & 74.8 & 120.4\\
\textsc{katayama2000} & 8.3 & 59.7 & 68.2 & -- & 17.5 & 125.3\\
\textsc{hasan2000ts} & 26.1 & 62.2 & 79.1 & 771.6 & 58.8 & 98.4\\
\textsc{merz2002greedy} & 77.7 & 68.6 & 72.7 & -- & 52.3 & 82.4\\
\textsc{pardalos2008} & 39.2 & 79.2 & 90.1 & -- & 5.5 & 35.9\\
\textsc{glover1998a} & 29.7 & 88.7 & 122.7 & -- & 96.3 & 125.2\\
\textsc{merz2002oneopt} & 60.5 & 100.0 & 113.7 & 117.2 & 103.9 & 151.3\\
\textsc{palubeckis2004bmst1} & 59.3 & 102.7 & 141.8 & 142.0 & 102.2 & 152.4\\
\textsc{beasley1998ts} & 75.9 & 122.6 & 138.0 & 140.8 & 104.3 & 156.3\\
\textsc{katayama2001} & 85.8 & 122.9 & 139.5 & 142.5 & 114.0 & 156.3\\
\textsc{lodi1999} & 117.5 & 131.9 & 150.8 & 205.2 & 72.4 & 342.2\\
\textsc{palubeckis2004bmst4} & 86.5 & 132.2 & 141.8 & 140.8 & 126.3 & 171.0\\
\textsc{beasley1998sa} & 101.0 & 133.5 & 143.6 & 367.4 & 132.0 & 163.4\\
\textsc{palubeckis2004bsts} & 66.0 & 137.5 & 141.8 & 142.0 & 121.6 & 174.5\\
\textsc{baseline} & 144.6 & 145.8 & 145.3 & -- & 166.7 & 170.1\\
\textsc{merz1999cross} & 79.5 & 267.6 & 840.2 & 993.8 & 124.0 & 382.4\\
\textsc{merz1999mutate} & 187.7 & 678.6 & 980.1 & 995.7 & 154.1 & 784.8\\
\textsc{desousa2013} & 692.2 & 896.2 & 967.7 & 995.6 & 689.9 & 912.8\\
\textsc{laguna2009ce} & 829.6 & 950.0 & 985.6 & 996.6 & 835.7 & 954.6\\
\bottomrule
\end{tabular}
\end{table}

\end{document}